\documentclass[twocolumn,english,aps,pra,superscriptaddress]{revtex4-2}
\usepackage[T1]{fontenc}
\usepackage[utf8]{inputenc}
\usepackage{babel}
\usepackage{amsmath}
\usepackage{graphicx}
\usepackage{orcidlink} 
\RequirePackage{color} 

\begin{document}
\title{ Correlation between Magnetic Properties and Quantum Entanglement in Trinuclear and Tetranuclear $Ni^{2+}$ and $Co^{2+}$ Complexes}
\author{Onofre Rojas\orcidlink{0000-0002-1681-3319}}
\email{ors@ufla.br}

\affiliation{Institute of Natural Science, Federal University of Lavras, Department
of Physics, Lavras, 37200-900, Brazil}
\author{Gayane Amatuni\orcidlink{0009-0002-8956-8577}}
\email{gayane@asls.candle.am}

\affiliation{CANDLE Synchrotron Research Institute, Acharyan 31, 0022 Yerevan,
Armenia}
\author{Vladimir V. Papoyan \orcidlink{0000-0001-6854-4723}}
\email{vpap@theor.jinr.ru}

\affiliation{Bogoliubov Laboratory of Theoretical Physics, Joint Institute for
Nuclear Research, Joliot-Curie 6, 141980 Dubna, Russian Federation}
\affiliation{Dubna State University, Universitetskaya 19, 141982 Dubna, Russian
Federation}
\author{L. N. Ananikyan\orcidlink{0009-0004-4606-7136}}
\email{lev.ananikyan@gmail.com}

\affiliation{A. Alikhanyan National Laboratory, (former Yerevan Physics Institute),
Alikhanian Br. 2, 0036 Yerevan, Armenia}
\author{N. Ananikian\orcidlink{0000-0001-8974-1275}}
\email{ananik@yerphi.am}

\affiliation{A. Alikhanyan National Laboratory, (former Yerevan Physics Institute),
Alikhanian Br. 2, 0036 Yerevan, Armenia}
\affiliation{CANDLE Synchrotron Research Institute, Acharyan 31, 0022 Yerevan,
Armenia}
\begin{abstract}
We study the magnetic and entanglement properties of experimentally motivated trinuclear and tetranuclear complexes of $Ni^{2+}$ and $Co^{2+}$ ions using an exact finite-cluster method based on experimentally determined parameters. Our theoretical calculations reveal that, at low temperatures, there is a close correlation between field-induced changes in magnetization, magnetic susceptibility and the variations of logarithmic negativity (LN) as a function of the external magnetic field.  For the trinuclear nickel complex $[C_{35}H_{37}Cl_{2}N_{6}Ni_{3}O_{9.5}]$, the logarithmic negativity, magnetization, and magnetic susceptibility were calculated as functions of the external magnetic field. The corresponding quantities were also investigated for the trinuclear cobalt complex $[Co(depa)Cl]_3$, which is characterized by frustration and degeneracy. In addition, we examine how the Dzyaloshinskii-Moriya interaction modifies the low-energy spectrum and the corresponding entanglement response. A tetranuclear nickel complex, [$Ni_4(HL1)_2(OAc)_6(MeOH)_2$], was also examined. The coexistence of ferromagnetic ($J_1$ > 0) and antiferromagnetic ($J_2, J_3 < 0$) exchange interactions lead to competing tendencies. The calculated logarithmic negativities exhibit characteristic symmetries along $L_{ij}$. The bond-resolved negativities further reveal how bipartite entanglement is redistributed among inequivalent spin pairs as the magnetic field is varied. The corresponding magnetic and entanglement properties were also studied for the tetranuclear cobalt complex [$Co_4(HL1)_2(OAc)_6(MeOH)_2$]. Its anisotropic field coupling produces state mixing that modifies both the magnetic response and the bond-resolved entanglement as functions of the external field.
Overall, our results indicate a pronounced correlation between magnetization jumps, magnetic susceptibility peaks, and plateaus or characteristic features in the logarithmic negativity as functions of the external magnetic field for complexes. At the same time, bond-resolved logarithmic negativity provides information beyond the global magnetic observables by resolving how quantum correlations are redistributed among inequivalent spin pairs.
These predictions motivate low-temperature future measurements as a function of the magnetic field, aimed at verifying the correspondence between magnetic anomalies and changes in bipartite quantum entanglement for molecular spin clusters.

\end{abstract}
\maketitle

\section{Introduction}\label{sec:1}

Molecular magnetic clusters composed of a small number of transition-metal
ions provide a versatile platform for investigating the interplay
between exchange interactions, magnetic anisotropy, and quantum correlations.
In particular, multinuclear complexes based on $Ni^{2+}$ and $Co^{2+}$ ions
exhibit a wide range of magnetic behaviors arising from their finite
size, geometric structure, and competing exchange pathways. Trinuclear
complexes often form linear or triangular arrangements, while tetranuclear
systems may realize more complex geometries such as cubane-like or
distorted square configurations. These systems have been extensively
studied experimentally, especially through measurements of magnetic
susceptibility and magnetization, which reveal signatures of antiferromagnetic
coupling, anisotropy effects, and field-induced transitions \citep{Naiya,Berry,Nakajima}.

The magnetic properties of such systems are closely related to fundamental
thermodynamic quantities, including magnetization and magnetic susceptibility,
which have long been used to characterize exchange interactions and
low-energy excitations in spin systems \citep{Kahn,Carlin}. In low-dimensional
quantum magnets, these quantities often exhibit characteristic features
such as magnetization plateaus and peaks in the susceptibility, reflecting
the discrete nature of the spectrum and the presence of field-induced
transitions \citep{hovh_nerses}. A well-known example is the mineral
azurite, described by a distorted diamond-chain model, where a 1/3
magnetization plateau has been observed and extensively analyzed \citep{Kikuchi,Rule,Jeschke,RuleReehuis,Lazaryan}.
Similar phenomena have been reported in a variety of one-dimensional
and cluster-based systems, including Heisenberg models on branched
chains and finite spin clusters, where plateaus and susceptibility
anomalies arise from the interplay between exchange interactions and
external fields \citep{Zad22,Zad221,Griset}.

In recent years, increasing attention has been devoted to the study of quantum correlations in ferromagnetic and antiferromagnetic systems, particularly in the context of quantitative measures of quantum entanglement. Quantum entanglement provides a natural
framework for characterizing correlations beyond classical descriptions
and has been shown to exhibit distinct signatures in low-dimensional
spin systems \citep{Sachdev,diep2013frustrated,lacroix2011introduction,glaser2003,Wiesniak}.
In several model systems and materials, including copper-based complexes
and Heisenberg clusters, it has been demonstrated that entanglement
measures such as concurrence, entanglement entropy, and logarithmic
negativity can display features that correlate with magnetic observables
such as susceptibility and magnetization \citep{Rojas,Torrico,GuSu,Zad22,Zad221,Biswas,rojas2025,Benabd,Chakhmakh}.
These results suggest that entanglement can serve as a complementary
probe of the underlying quantum states.

For multinuclear $Ni^{2+}$ and $Co^{2+}$ complexes, previous studies have
primarily focused on reproducing experimental magnetic properties
and identifying effective exchange parameters \citep{Naiya,Berry,Nakajima}.
Although entanglement and other quantum correlation measures have
been investigated in related systems \citep{Plaul,Ghannadan,Zad_2025,Biswas2,Kalita},
a systematic analysis that connects magnetic observables and entanglement
to the structure of the underlying energy spectrum in experimentally
relevant complexes remains limited. In particular, it is not yet fully
understood how features such as magnetization plateaus, susceptibility
peaks, and entanglement variations can be interpreted within a unified
framework based on the evolution of the low-energy eigenstates.

In antiferromagnetic metal-containing complexes, magnetic and quantum
correlation properties are strongly influenced by external magnetic
fields, single-ion anisotropy, and anisotropic exchange interactions
such as the Dzyaloshinskii-Moriya term. These ingredients can significantly
modify the low-energy spectrum and, consequently, the behavior of
magnetization, susceptibility, and entanglement measures in finite
spin systems \citep{Fabricio,LiHe,Abgar,papoyan2024,ananikian2023echaya,Sahbi,HovhStrechka,Griset}.

From a broader perspective, quantum correlation quantifiers such as
concurrence, entanglement entropy, and logarithmic negativity have
been widely used to characterize the nonclassical properties of spin
systems and to explore their potential relevance for quantum information
processing, quantum communication, and spin-based technologies \citep{Vedral2006,Nielsen,Kimble,Mahmud,Hasan,Han2023,MacDonald,Calvo}.
In this context, molecular spin clusters provide a controlled setting
in which magnetic observables and quantum correlations can be analyzed
simultaneously.

In this work, we investigate the magnetic and quantum entanglement properties of trinuclear, tetranuclear nickel and cobalt ion complexes as a function of the external magnetic field using an exact calculation method for finite clusters. 

Starting from experimentally motivated Hamiltonians, we compute the magnetic susceptibility as a function
of temperature and analyze the field dependence of the magnetization,
magnetic susceptibility, and logarithmic negativity. This approach enables direct comparison with experimental data while providing theoretical insight into the microscopic origin underlying the behavior observed experimentally.

We show that these properties are governed by a small subset of eigenstates
that sequentially become the ground state as the magnetic field varies.
By analyzing the full energy spectrum, we demonstrate that magnetization
plateaus, susceptibility peaks, and variations of the logarithmic
negativity admit a unified interpretation in terms of field-induced
level crossings in the low-energy sector. In tetranuclear systems,
competing exchange interactions lead to a nontrivial spatial redistribution
of quantum correlations, which can be resolved through bond-dependent
entanglement measures. In cobalt-based complexes, anisotropy and Dzyaloshinsky-Moriya
interactions modify the spectral structure, shifting the ground-state
crossings and consequently altering both magnetic and entanglement
properties.

In contrast to previous studies on molecular spin clusters and related
Heisenberg models \citep{Rojas,Torrico,GuSu,Zad22,Zad221,Biswas,rojas2025,Benabd,Chakhmakh,Ghannadan,Zad_2025,Biswas2,Kalita},
where magnetic observables and entanglement measures have typically
been analyzed separately or within simplified theoretical settings,
the present work provides a unified description of both quantities
in experimentally relevant multinuclear $Ni^{2+}$ and $Co^{2+}$ ion complexes.
In particular, we demonstrate that magnetization plateaus, susceptibility
peaks, and variations of the logarithmic negativity can all be consistently
interpreted in terms of the field-driven evolution of the low-energy
spectrum. Furthermore, for tetranuclear clusters, we show that competing
exchange interactions lead to a bond-dependent redistribution of quantum
correlations, which is directly resolved through logarithmic negativity.
The inclusion of anisotropy and Dzyaloshinskii-Moriya interactions
in cobalt-based systems further allows us to elucidate how state mixing
and avoided level crossings modify both magnetic and entanglement
properties. This combined analysis establishes a direct and systematic
connection between spectral structure, magnetic response, and quantum
correlations in experimentally motivated finite spin systems.

The paper is organized as follows. In Sec. (\ref{sec:2}), we introduce the finite-cluster Hamiltonian framework and define the relevant thermodynamic and entanglement quantities. In Sec. (\ref{sec:3}), we analyze the
magnetic and entanglement properties of trinuclear nickel and cobalt complexes. In Sec. (\ref{sec:4}), we extend the analysis to tetranuclear systems, emphasizing the role of competing interactions and anisotropy.
Finally, Sec. (\ref{sec:5}) summarizes the main results.

The manuscript is organized as follows: Sec. (II)  introduces the finite-cluster Hamiltonian framework and define the relevant thermodynamic and entanglement quantities. Sec. (III) analyzes the magnetic and entanglement  properties of trinuclear nickel and cobalt ion complexes. Sec. (IV) extends the analysis to tetranuclear systems, emphasizing the role of competing interactions.Finally, Sec. (V) summarizes the main results.

\section{Model and Definitions}\label{sec:2}

The magnetic properties of the trinuclear and tetranuclear nickel
and cobalt complexes considered below are described within a finite-cluster
spin Hamiltonian framework. Since the compounds studied experimentally
are molecular clusters with a finite number of magnetic ions, the
relevant Hilbert space is finite dimensional, and all thermodynamic
quantities can be obtained from exact diagonalization of the corresponding
cluster Hamiltonian. This approach allows us to analyze on equal footing
the temperature dependence of the magnetic susceptibility, the field
dependence of the magnetization, and the bipartite thermal entanglement
between selected magnetic ions.

For a given cluster, the Hamiltonian can be written in the general
form
\begin{alignat}{1}
\mathcal{H}= & -\sum_{\langle ij\rangle}J_{ij}\,\mathbf{S}_{i}\cdot\mathbf{S}_{j}+\sum_{\langle ij\rangle}\mathbf{G}_{ij}\cdot\left(\mathbf{S}_{i}\times\mathbf{S}_{j}\right)\nonumber \\
 & +\sum_{i}D_{i}(S^{z}_{i})^{2}-\mu_{\mathrm{B}}\sum_{i}\mathbf{h}\cdot\mathbf{g}_{i}\cdot\mathbf{S}_{i},\label{ham}
\end{alignat}
where $\mathbf{S}_{i}$ denotes the spin operator at site $i$, $J_{ij}$
are exchange couplings, $\mathbf{G}_{ij}$ are Dzyaloshinskii-Moriya
interaction vectors, $D_{i}$ are single-ion anisotropy parameters,
$\mathbf{h}$ is the applied magnetic field, and $\mathbf{g}_{i}$
is the corresponding g-tensor. The explicit form of $\mathcal{H}$
depends on the geometry and magnetic ions of each complex, and will
be specified in Secs. (\ref{sec:3}) and (\ref{sec:4}) for the different
trinuclear and tetranuclear compounds. This unified notation is convenient
because it makes clear that all systems studied in this work are particular
realizations of the same finite-cluster spin framework. 

In the following, $h$ denotes the relevant scalar field component
for the specific geometry considered.

At thermal equilibrium, the state of the system is determined by the
density matrix
\begin{equation}
\hat{\rho}(T)=\frac{e^{-\mathcal{H}/k_{B}T}}{Z}=\sum_{i}\frac{e^{-E_{i}/k_{B}T}}{Z}|\psi_{i}\rangle\langle\psi_{i}|,\label{rho-1}
\end{equation}
where $E_{i}$ are the eigenvalues of the Hamiltonian and the partition
function\citep{Baxter} is $Z=\sum_{i}e^{-E_{i}/k_{B}T}$, and the
magnetization is defined as $M=-\frac{\partial F}{\partial h}$, $F=-k_{B}T\ln Z$,
and the magnetic susceptibility is given by $\chi=\frac{\partial M}{\partial h}$.

At low temperatures, these quantities are mainly governed by the lowest-energy
states, so that magnetization plateaus and susceptibility peaks originate
from field-driven changes in the low-lying spectrum.

To quantify bipartite quantum correlations, we consider the reduced
density matrix $\rho_{ab}$, obtained by tracing out all degrees of
freedom except for a selected pair of spins. Here we consider spin-1
and spin-3/2 systems, the degree of pairwise entanglement can be characterized
by the negativity $Ne$ \citep{Vidal,Wang}, defined as

\begin{equation}
Ne=\sum_{i}|\mu_{i}|,\label{negat1-1}
\end{equation}
where $\mu_{i}$ are the negative eigenvalues of the partially transposed
density matrix $\rho^{T_{1}}_{ab}$. The partial transpose with respect
to subsystem 1 is defined as

\begin{equation}
\langle i_{1},j_{2}|\rho^{T_{1}}_{ab}|k_{1},l_{2}\rangle=\langle k_{1},j_{2}|\rho_{ab}|i_{1},l_{2}\rangle.\label{rhoab-1}
\end{equation}

Equivalently, the negativity \ref{rhoab-1} can be written as

\begin{equation}
Ne=\frac{\|\rho^{T_{1}}_{ab}\|_{1}-1}{2},
\end{equation}

where $\|\rho^{T_{1}}_{ab}\|_{1}=\mathrm{Tr}\sqrt{(\rho^{T_{1}}_{ab})^{\dagger}\rho^{T_{1}}_{ab}}$
is the trace norm.

In addition, we employ the logarithmic negativity $LN$, which is
defined as \citep{Vidal} 

\begin{equation}
LN=\log_{2}\left(\|\rho^{T_{1}}_{ab}\|_{1}\right)=\log_{2}\left(\sum_{k}|\lambda_{k}|\right),\label{ln-1}
\end{equation}

where $\lambda_{k}$ are the eigenvalues of $\rho^{T_{1}}_{ab}$.
The logarithmic negativity provides a convenient measure of bipartite
entanglement, with $LN=0$ for separable states and $LN>0$ indicating
entanglement.

Within this finite-cluster framework, the field dependence of magnetization,
susceptibility, and logarithmic negativity can be directly related
to the evolution of the eigenstates of the Hamiltonian. In particular,
changes in the ground state and low-lying excited states as a function
of the external magnetic field lead to characteristic features such
as magnetization plateaus, susceptibility peaks, and variations of
the pairwise entanglement.

In the following sections, we apply this formalism to specific trinuclear
and tetranuclear nickel and cobalt complexes, using experimentally
determined parameters for the exchange interactions and anisotropies.

\section{Trinuclear Nickel and Cobalt complexes}\label{sec:3}

\subsection{Trinuclear Nickel complex $[\text{C}_{35}\text{H}_{37}\text{Cl}_{2}\text{N}_{6}\text{Ni}_{3}\text{O}_{9.5}]$
1 (complex 3 \citep{Naiya})}\label{sec:2a}

Magnetic measurements for the trinuclear nickel complex $[{\rm C}_{35}{\rm H}_{37}{\rm Cl}_{2}{\rm N}_{6}{\rm Ni}_{3}{\rm O}_{9.5}]$
reported in Ref. \citep{Naiya} reveal that the bridging geometry
induces predominantly antiferromagnetic interactions between the $Ni^{2+}$
ions. This system can be modeled as a spin-1 trimer with nearest-neighbor
exchange coupling and single-ion anisotropy.

To analyze its magnetic and entanglement properties, we consider the spin-1 Hamiltonian
\begin{equation}
\mathcal{H}=-2J(\mathbf{S}_{1}\cdot\mathbf{S}_{2}+\mathbf{S}_{2}\cdot\mathbf{S}_{3})+D\sum^{3}_{i=1}(S^{z}_{i})^{2} - 2 g\mu_{B}h_{eff}\sum^{3}_{i=1}S^{z}_{i}\label{H_nick3}
\end{equation}
where $J=-1.13\,{\rm cm}^{-1}$, $g=2.18$, and $D=8.1$ are taken
from Ref.\citep{Naiya}. 
In the our analytical calculations, we use a rescaled field
$h_{eff} = \sqrt{S(S + 1)} h$, corresponding to a phenomenological renormalization of the magnetic moment.

The system is treated exactly by diagonalizing
the Hamiltonian in the finite Hilbert space of the spin-1 trimer.

\subsubsection{Magnetic susceptibility}

\begin{figure}[htt!]
\includegraphics[width=80mm]{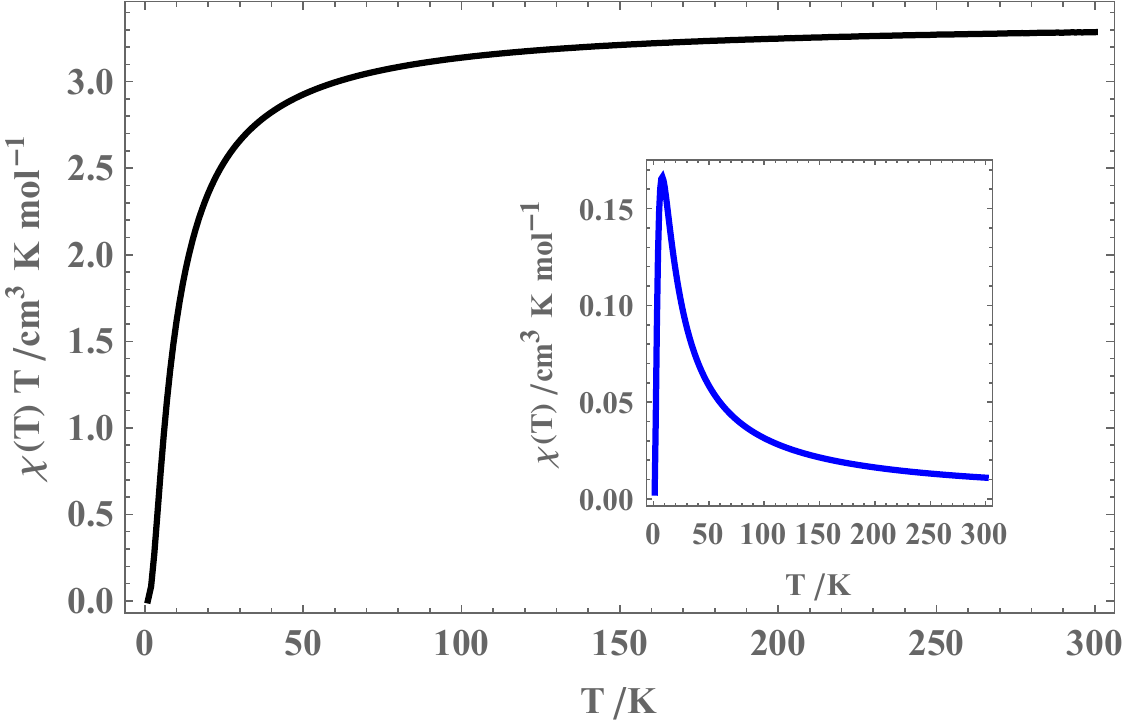} \caption{Temperature dependence of the magnetic susceptibility $\chi$ and
$\chi T$ for the trinuclear nickel complex \textbf{1}, with $J=-1.13\,\mathrm{cm}^{-1}$,
$g=2.18$, and $D=8.1$.}
\label{nick3_xt}
\end{figure}

The temperature dependence of the magnetic susceptibility $\chi(T)$
and $\chi(T)T$ is shown in Fig. \ref{nick3_xt}. The exact results
reproduce the experimental behavior reported in Ref. \citep{Naiya},
confirming that the effective trimer Hamiltonian (\ref{H_nick3})
captures the dominant magnetic interactions in this compound.

At low temperatures, the susceptibility is governed by the lowest-energy
states of the cluster. The smooth variation of $\chi(T)$ reflects
the thermal population of excited states above the singlet-like ground
state favored by the antiferromagnetic exchange coupling.

\subsubsection{Field-dependent magnetic properties and entanglement}

\begin{figure}

\noindent\begin{minipage}[t]{1\columnwidth}%
(a)

\includegraphics[width=50mm]{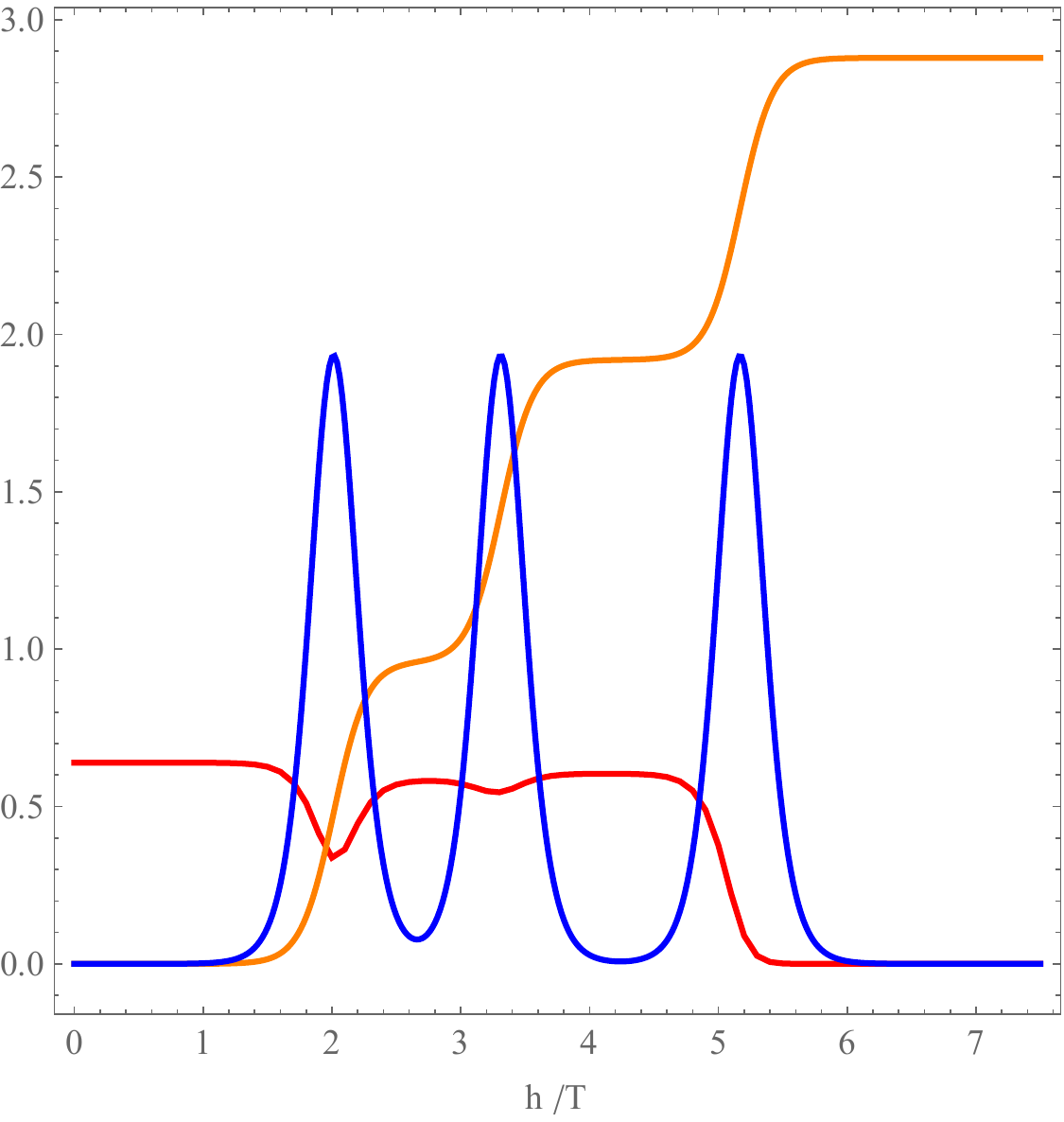} 

(b)

\includegraphics[width=50mm]{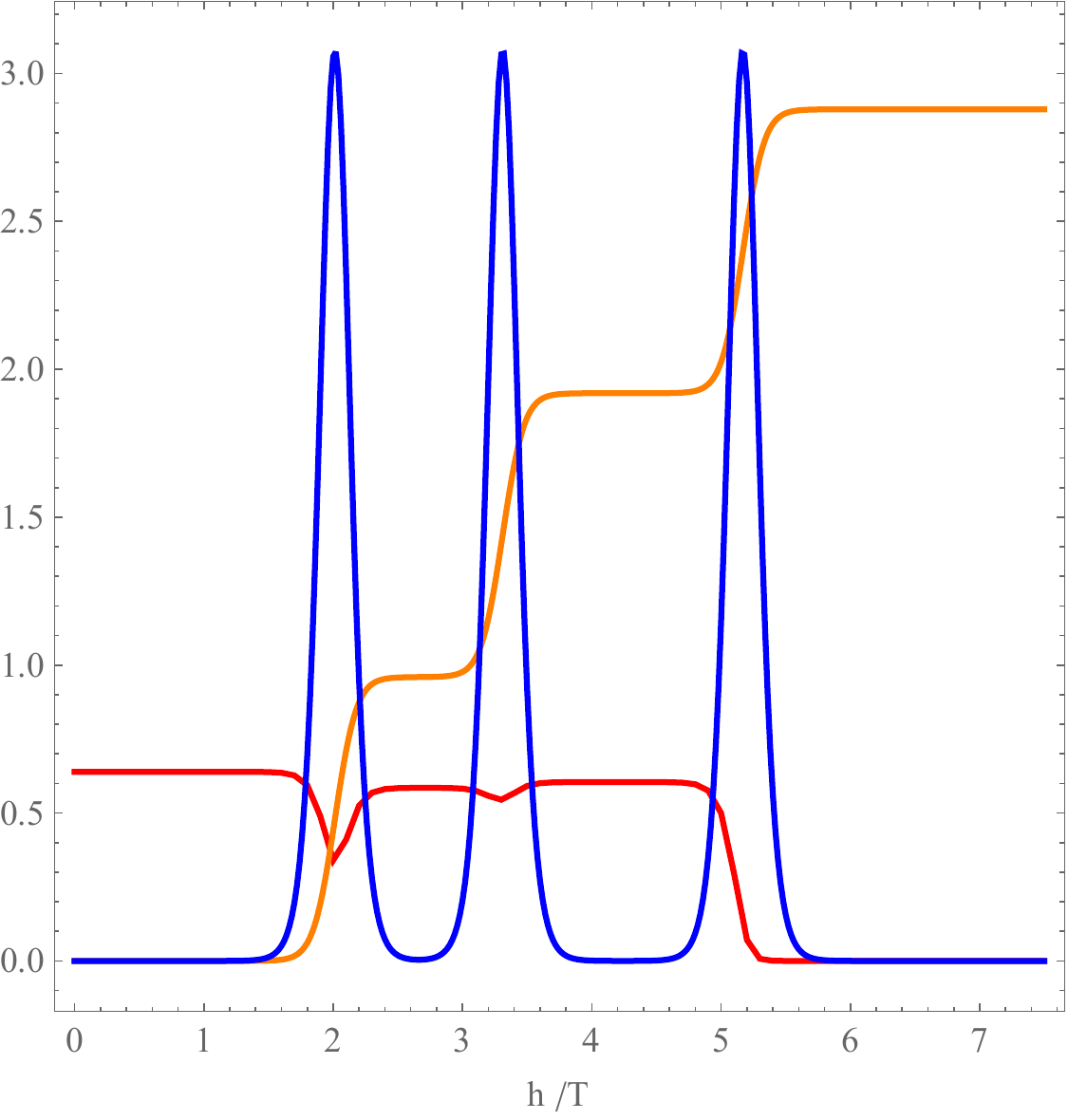}%
\end{minipage}

\caption{Logarithmic negativity $LN$ (red), magnetization $M$ (orange), and
magnetic susceptibility $\chi$ (blue) as functions of the magnetic
field $h$ for the trinuclear nickel complex \textbf{1}, with $J=-1.13\,\mathrm{cm}^{-1}$,
$g=2.18$, and $D=8.1$, at (a) $T=0.5\,\mathrm{K}$ and (b) $T=0.3\,\mathrm{K}$.}

\label{nick3_lnmx_03_05}
\end{figure}

We now analyze the field dependence of the magnetization $M(h)$,
magnetic susceptibility $\chi(h)$, and logarithmic negativity $LN(h)$
at low temperatures, shown in Fig. \ref{nick3_lnmx_03_05}.

The magnetization exhibits a sequence of plateaus separated by sharp
increases at well-defined values of the magnetic field. Introduced
in Sec.\ref{sec:2}, these features originate from level crossings
in the energy spectrum of the Hamiltonian (\ref{H_nick3}). As the
magnetic field increases, the Zeeman term lowers the energy of states
with larger total spin projection $S^{z}_{{\rm tot}}$, leading to
successive changes in the ground state. At low temperatures, $M(h)\approx-\frac{\partial E_{0}(h)}{\partial h}$,
so each change of the ground state produces a discontinuity in the
slope of $E_{0}(h)$, and hence a step in the magnetization curve.

The magnetic susceptibility $\chi(h)$ exhibits pronounced peaks at
the same field values. These peaks arise from the enhanced response
of the system near level crossings, where two competing states become
nearly degenerate and the second derivative of the free energy with
respect to the field is large.

The logarithmic negativity $LN(h)$ shows plateau-like behavior with
abrupt changes at the same critical fields. This correlation is a
direct consequence of the fact that each eigenstate of the trimer
possesses a distinct pattern of quantum correlations between the spins.
When the ground state changes due to a level crossing, the reduced
density matrices of spin pairs are modified, leading to a sudden change
in the bipartite entanglement.

Therefore, the simultaneous occurrence of: magnetization steps, susceptibility
peaks, and changes in $LN$, reflects a field-driven reorganization
of the ground-state wavefunction of the finite cluster. In this sense,
the logarithmic negativity provides a complementary probe of the same
underlying spectral mechanism that governs the magnetic response.
A similar study of the azurite mineral within the mean-field approximation
was reported in \citep{Lazaryan}. 

\subsubsection{Spectra}

\begin{figure}
\includegraphics[scale=0.42]{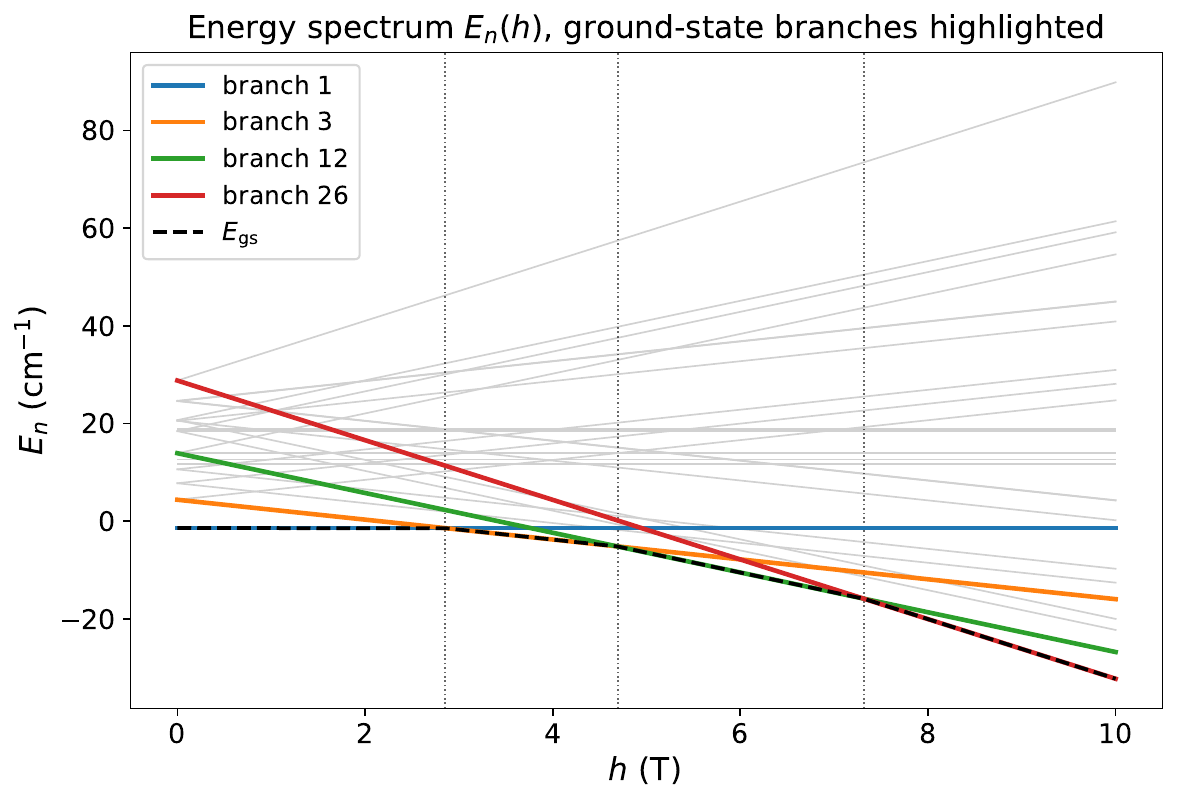}\caption{Energy spectrum $E_{n}(h)$ as a function of the magnetic field h
for the spin-1 nickel trimer. All $27$ levels are shown in gray,
while ground-state branches are highlighted. The dashed line denotes
the ground-state energy, and vertical lines mark the transition fields.}

\label{Fig-spc-3}
\end{figure}

To elucidate the microscopic origin of the field-dependent magnetic
and entanglement properties, we analyze the full energy spectrum of
the spin-1 nickel trimer as a function of the applied magnetic field,
shown in Fig.\ref{Fig-spc-3}. Although the Hilbert space has dimension
$3^{3}=27$, only a small subset of eigenstates becomes the ground
state in distinct field intervals. These branches are highlighted
in the figure, while the remaining excited states are shown in gray.

This demonstrates that the macroscopic response is governed by a reduced
set of competing eigenstates, despite the relatively large Hilbert
space. The sequence of ground-state crossings determines the magnetization
plateaus and the corresponding peaks in the magnetic susceptibility
observed in Fig.\ref{nick3_lnmx_03_05}, as well as the changes in
the logarithmic negativity. In particular, each transition field corresponds
to a rearrangement of the lowest-energy configuration driven by the
competition between exchange interactions, single-ion anisotropy,
and Zeeman energy.

\subsubsection{Role of single-ion anisotropy}

\begin{figure}[!ht]
\includegraphics[scale=0.45]{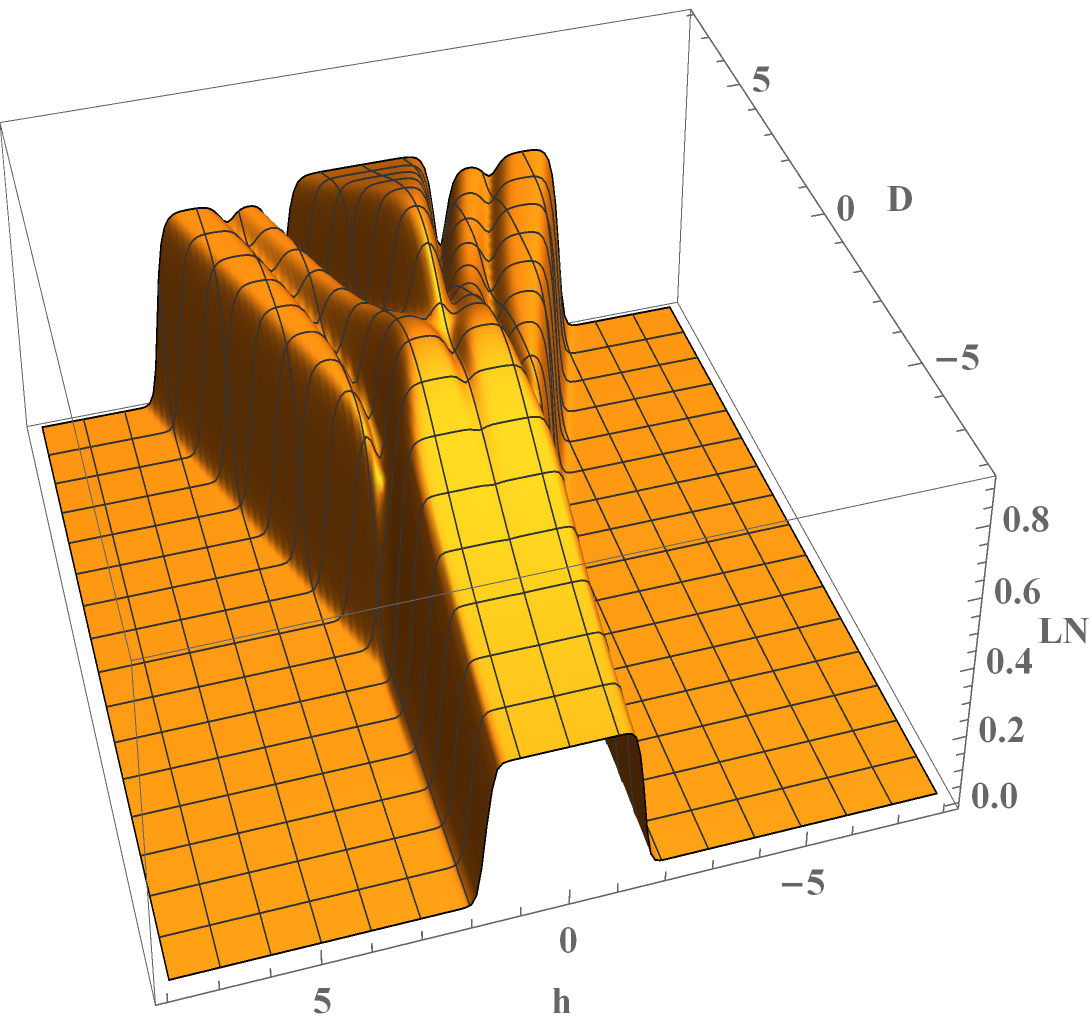} \caption{The logarithmic negativity $LN$ as a function of external magnetic
field $h$ and single-ion anisotropy $D$ for trinuclear nickel complex
\textbf{1} ($J=-1.13\mathrm{cm}^{-1}$, $g=2.18$) at low temperature
$T=0.5\mathrm{K}$.}
\label{nick3_lndh_05}
\end{figure}

The combined dependence of the logarithmic negativity on the magnetic
field and the single-ion anisotropy $D$ is shown in Fig. \ref{nick3_lndh_05}.
The anisotropy term $D(S^{z}_{i})^{2}$ modifies the relative energies
of the local spin states and thus shifts the positions of the level
crossings in the spectrum.

As a result, the boundaries between the entanglement plateaus are
displaced in the $(h,D)$ parameter space. This demonstrates that
the redistribution of quantum correlations in the trimer can be tuned
not only by both the external field and the local anisotropy, which
controls the structure of the low-lying eigenstates.

\subsubsection{Summary of the trimer behavior}

In summary, the trinuclear nickel ions complex \textbf{1} exhibits a clear quantum correlation between magnetic properties (magnetization jumps, magnetic susceptibility peaks) and logarithmic negativity (plateaus, jumps) at low temperatures as a function of the external magnetic field. This was demonstrated at experimental temperatures T=0.5K and T=0.3K. 

Within the exact finite-cluster description, all observed features
can be traced back to the evolution of the low-energy spectrum under
an external magnetic field. The logarithmic negativity thus provides
additional insight into the microscopic rearrangement of spin correlations
associated with field-induced ground-state transitions.

\subsection{Trinuclear Cobalt complex $[\text{Co(depa)Cl}]_{3}$ 2 (complex
1 \citep{Berry})}\label{sec:2b}

The trinuclear cobalt complex $[{\rm Co}({\rm depa}){\rm Cl}]_{3}$
investigated in Ref. \citep{Berry} consists of three $Co^{2+}$ ions
coupled through bridging ligands, forming a finite magnetic cluster
with spin $S=3/2$ at each site. Due to the larger spin and the presence
of significant anisotropy and spin-orbit effects in $Co^{2+}$, this system
exhibits a richer magnetic structure compared to the nickel trimer.

To describe its magnetic properties, we consider the effective spin-3/2
Hamiltonian
\begin{eqnarray}
\begin{aligned}\mathcal{H}=-2J(\mathbf{S}_{1}\cdot\mathbf{S}_{2}+\mathbf{S}_{1}\cdot\mathbf{S}_{3}+\mathbf{S}_{2}\cdot\mathbf{S}_{3})\\
-\sqrt{\tfrac{3}{2}\left(\tfrac{3}{2}+1\right)}g\mu_{B}h\sum^{3}_{i=1}S^{z}_{i},
\end{aligned}
\label{H_co3}
\end{eqnarray}
with parameters $J=-2.85\,{\rm cm}^{-1}$ and $g=2.74$ taken from
Ref. \citep{Berry}. The Hamiltonian is diagonalized exactly in the
finite Hilbert space of the trimer.

\subsubsection{Magnetic susceptibility}

\begin{figure}[htt!]
\includegraphics[width=80mm]{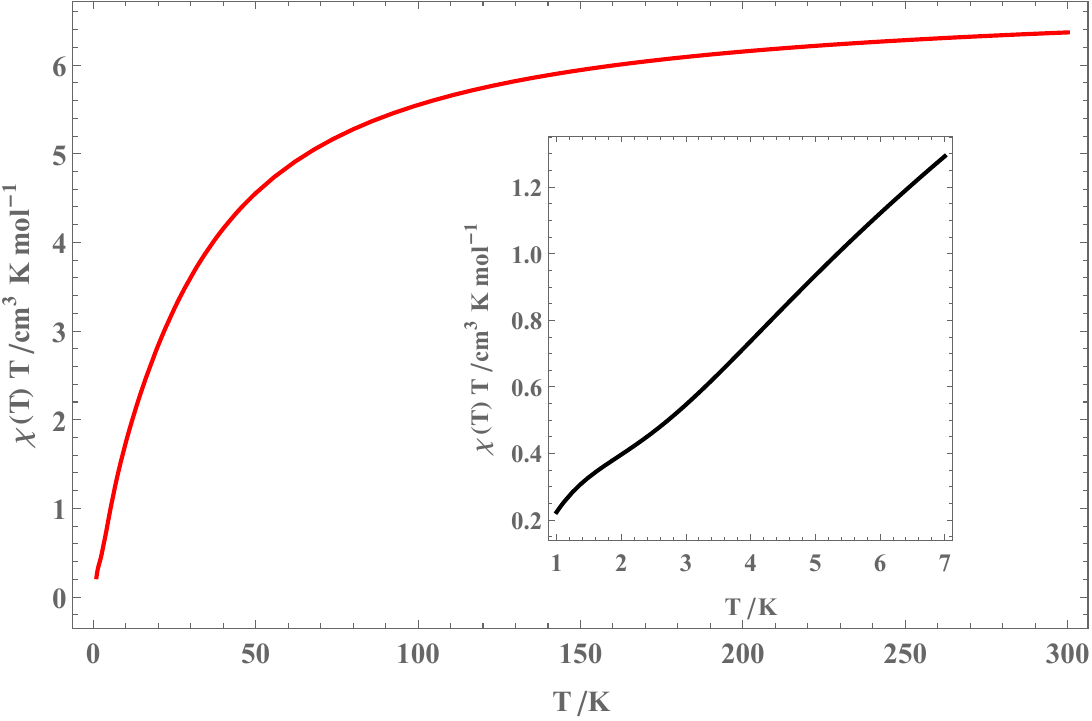} \caption{Temperature dependence of $\chi T$ for the trinuclear cobalt complex
\textbf{2} at $h=0.5T$.}
\label{co3_xt}
\end{figure}

The temperature dependence of the magnetic susceptibility $\chi(T)T$
is shown in Fig. \ref{co3_xt}. The exact results reproduce the experimental
behavior reported in Ref. \citep{Berry} (Fig. 5 of \citep{Berry}),
confirming that the effective Hamiltonian captures the dominant exchange
interactions between the$Co^{2+}$ ions.

Compared to the spin-1 nickel case, the larger local spin $S=3/2$
leads to a denser spectrum of low-lying states. As a consequence,
thermal fluctuations populate a larger number of excited states, which
contributes to the smoother temperature dependence of the susceptibility.

\subsubsection{Field dependence and spectral structure}

\begin{figure}[htt!]
\noindent\begin{minipage}[t]{1\columnwidth}%
(a)

\includegraphics[width=50mm]{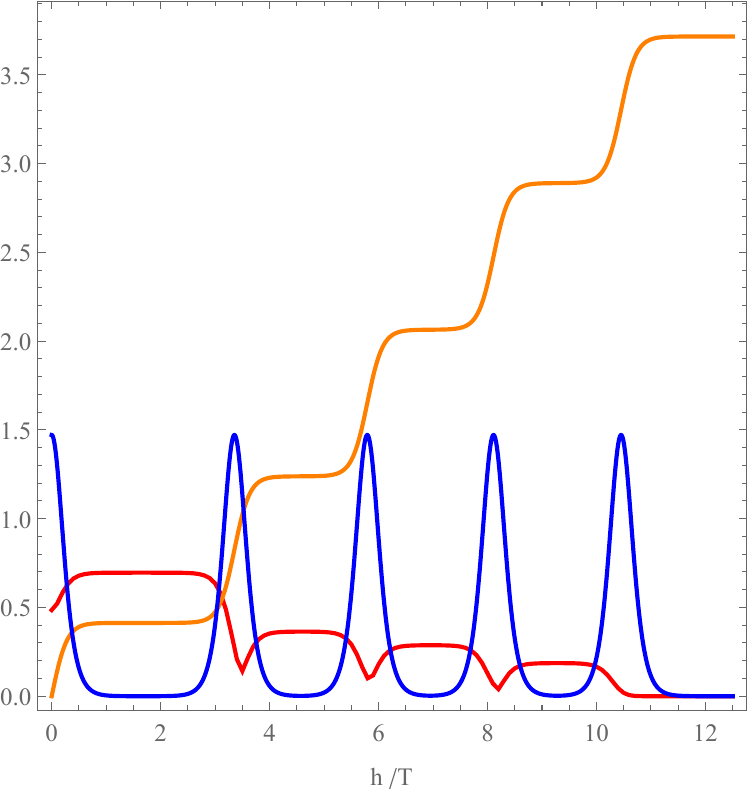}

(b)

\includegraphics[width=50mm]{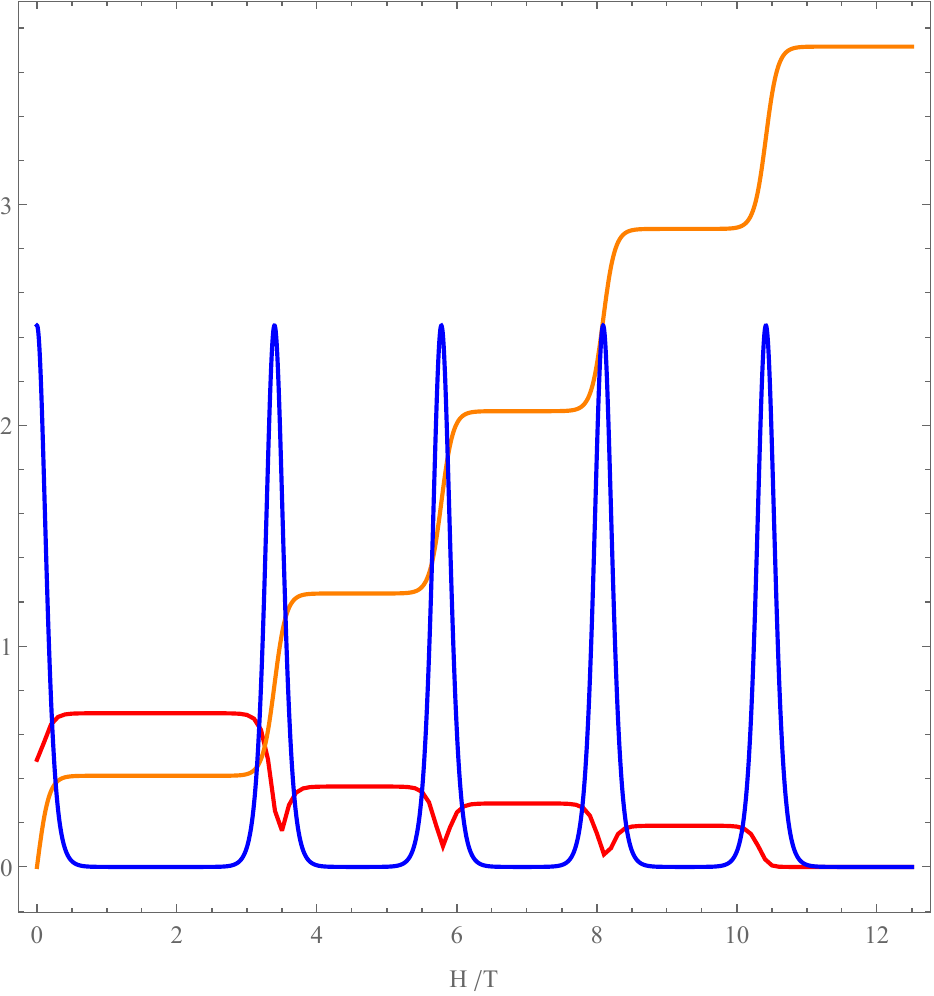}%
\end{minipage}

\caption{Logarithmic negativity $LN$ (red), magnetization $M$ (orange), and
magnetic susceptibility $\chi$ (blue) as functions of the magnetic
field $h$ for the trinuclear cobalt complex \textbf{2}, with $J=-2.85\,\mathrm{cm}^{-1}$
and $g=2.74$, at (a) $T=0.5K$ and (b) $T=0.3K$.}
\label{co3_lnmx_03_05}
\end{figure}

The field dependence of the magnetization $M(h)$, magnetic susceptibility
$\chi(h)$, and logarithmic negativity $LN(h)$ at low temperatures
is shown in Fig. \ref{co3_lnmx_03_05}. As in the nickel trimer, the
magnetization exhibits a sequence of plateaus separated by sharp increases.

Within the finite-cluster framework, these features originate from
field-induced level crossings in the spectrum of the Hamiltonian (\ref{H_co3}).
The Zeeman term favors states with larger total spin projection $S^{z}_{{\rm tot}}$,
and increasing the magnetic field leads to successive changes in the
ground state. At low temperatures, the magnetization is dominated
by the lowest-energy level, $M(h)\approx-\frac{\partial E_{0}(h)}{\partial h}$,
so that each ground-state transition produces a step in $M(h)$.

The magnetic susceptibility $\chi(h)$ exhibits peaks at the same
field values, reflecting the enhanced response of the system near
these level crossings. Due to the larger spin $S=3/2$, the spectrum
contains more closely spaced levels than in the nickel case, which
results in a richer structure of plateaus and susceptibility peaks. Moreover, the antiferromagnetic trinuclear $Co^{2+}$ ion complex   [Co(depa)Cl]3  is characterized by frustration and degeneracy.

\subsubsection{Entanglement and its relation to magnetic response}

The logarithmic negativity $LN(h)$ displays plateau-like regions
separated by sharp variations, which occur at the same critical fields
as the magnetization steps and susceptibility peaks. This behavior
reflects the fact that each eigenstate of the trimer is characterized
by a distinct pattern of quantum correlations between the $Co^{2+}$ ions.

As the magnetic field drives the system through successive ground-state
transitions, the structure of the many-body wavefunction changes,
leading to a redistribution of pairwise entanglement. Therefore, the
observed correspondence between $M(h)$, $\chi(h)$, and $LN(h)$
is a manifestation of a common underlying mechanism, namely the evolution
of the low-energy spectrum of the finite cluster.

\subsubsection{Effect of Dzyaloshinsky-Moriya interaction}

\begin{figure}[!ht]
\includegraphics[scale=0.65]{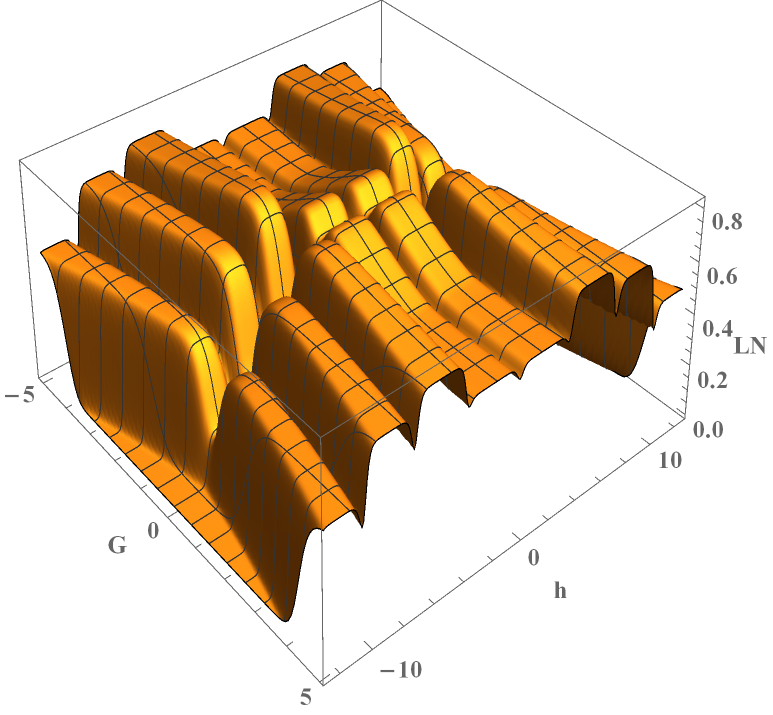} \caption{Logarithmic negativity $LN$ as a function of the magnetic field $h$
and Dzyaloshinsky-Moriya interaction parameter $G$ for the trinuclear
cobalt complex \textbf{2} at $T=0.5\,\mathrm{K}$.}
\label{co3_lngh_05}
\end{figure}

To further analyze the role of anisotropic interactions, we include
the DM term
\begin{equation}
G\sum^{3}_{i=1}(S^{x}_{i}S^{y}_{i+1}-S^{y}_{i}S^{x}_{i+1})\label{DM}
\end{equation}
with periodic boundary conditions. The resulting dependence of the
logarithmic negativity on the magnetic field and the DM interaction
strength $G$ is shown in Fig. \ref{co3_lngh_05}.

The DM interaction breaks the rotational symmetry of the isotropic
Heisenberg model and mixes states with different internal spin structure
while preserving the $U(1)$ symmetry around $z$. As a consequence,
it modifies the structure of the eigenstates and shifts the positions
of the level crossings. This leads to a deformation of the entanglement
plateaus in the $(h,G)$ parameter space.

In particular, the DM interaction enhances quantum fluctuations and
can either increase or suppress the pairwise entanglement depending
on the field regime. This demonstrates that anisotropic interactions
provide an additional control parameter for tuning the quantum correlations
and frustration.

\subsubsection{Summary of the cobalt trimer behavior}

In summary, the trinuclear cobalt complex \textbf{2} exhibits a richer
magnetic and entanglement structure compared to the nickel case, due
to the larger spin and the presence of anisotropic interactions. Within
the exact finite-cluster description, the magnetization plateaus,
susceptibility peaks and entanglement variations all originate from
the field-driven evolution of the low-energy spectrum.

The logarithmic negativity thus serves as a sensitive indicator of the rearrangement of quantum correlations driven by antisymmetric (AS) exchange, also known as the Dzyaloshinskii-Moriya interaction (DMI) and a magnetic field $h$ (Fig. 7) in the case of the trinuclear cobalt complex 2 at a temperature of $ T=0.5$K. 

associated with ground-state
transitions, and its behavior can be significantly modified by the
inclusion of Dzyaloshinsky-Moriya interactions.

\section{Tetranuclear Nickel and Cobalt complexes}\label{sec:4}

\begin{figure}[htt!]
\includegraphics[width=60mm]{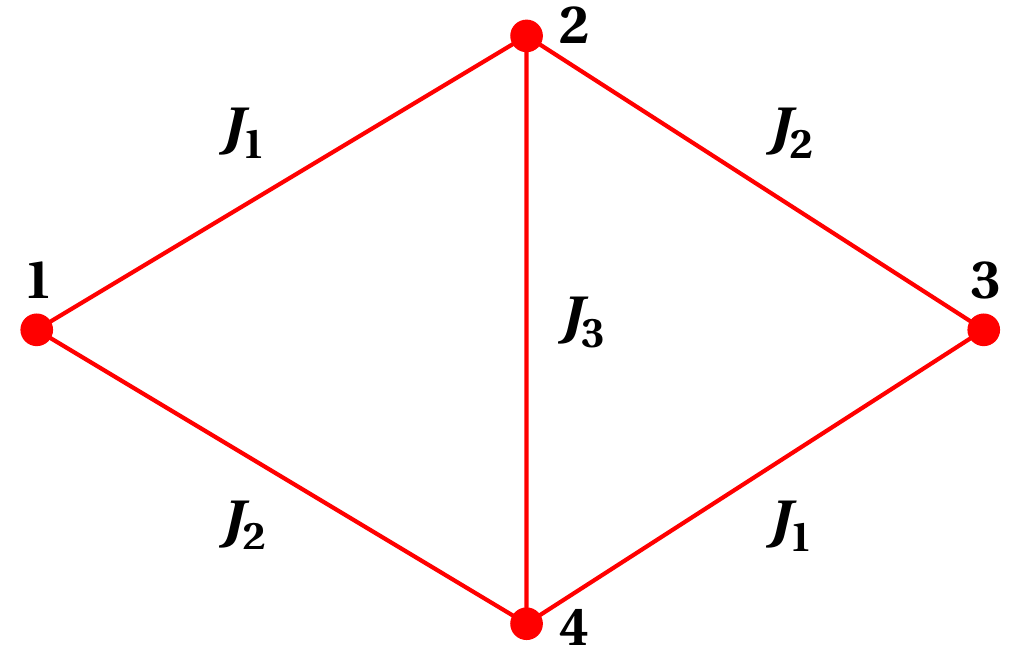} \caption{The exchange coupling scheme for tetranuclear nickel and cobalt complexes.}
\label{scheme}
\end{figure}

Nakajima et al., in \citep{Nakajima} investigated the synthesis,
structural characterization, magnetic behavior, and polymeric assembly
of tetranuclear Ni$^{2+}$ and Co$^{2+}$ complexes supported by unsymmetrical
amine‑diol ligands. By systematically varying the metal ions (Ni or
Co), the ligand substituent (benzyl, 4‑methylbenzyl, 2‑naphthalenylmethyl),
and the solvent/alcohol used, they produced a variety of complexes
with subtly different geometries and properties. The exchange coupling
scheme for tetranuclear nickel and cobalt complexes, as suggested
in \citep{Nakajima}, is shown in Fig.\ \ref{scheme}

\subsection{ Tetranuclear Nickel complex $[\text{Ni}_{4}(\text{H}{\bf \text{\textbf{L}}^{1}})_{3}(\text{OAc})_{6}(\text{MeOH)}_{2}]$
3 (complex 1a \citep{Nakajima})}\label{sec:4a}

The tetranuclear nickel complex $[{\rm Ni}_{4}({\rm HL}_{1})_{3}({\rm OAc})_{6}({\rm MeOH})_{2}]$
studied in Ref. \citep{Nakajima} consists of four$Ni^{2+}$ ions ($S=1$)
coupled through a nontrivial network of exchange interactions, as
illustrated in Fig. \ref{scheme}. The geometry of this cluster introduces
competing interactions between different pairs of spins, leading to
a richer magnetic and correlation structure compared to the trinuclear
case.

\begin{figure}[htt!]
\includegraphics[width=60mm]{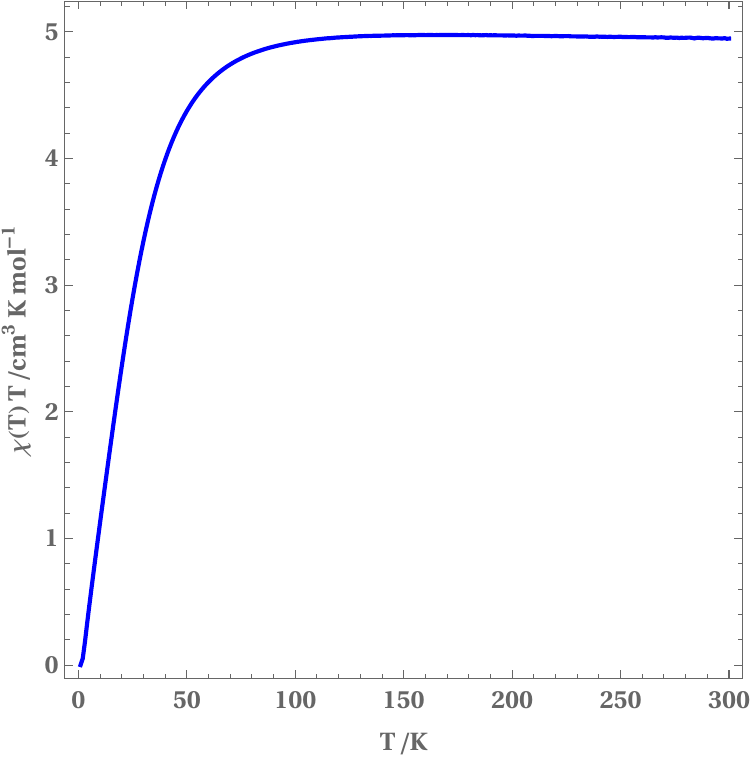} \caption{Temperature dependence of $\chi T$ for the tetranuclear nickel complex
\textbf{3}, with $J_{1}=22.6\,\mathrm{cm}^{-1}$, $J_{2}=-8.8\,\mathrm{cm}^{-1}$,
$J_{3}=-8.8\,\mathrm{cm}^{-1}$, and $g_{z}=2.2$.}
\label{nick_xt}
\end{figure}

To model this system, we consider the Hamiltonian

\begin{equation}
\begin{aligned}\mathcal{H}= & -J_{1}(\mathbf{S}_{1}\cdot\mathbf{S}_{2}+\mathbf{S}_{3}\cdot\mathbf{S}_{4})-J_{2}(\mathbf{S}_{2}\cdot\mathbf{S}_{3}+\mathbf{S}_{4}\cdot\mathbf{S}_{1})\\
 & -J_{3}\mathbf{S}_{1}\cdot\mathbf{S}_{3}-2g_{z}\mu_{B}h\sum^{4}_{i=1}S^{z}_{i},
\end{aligned}
\label{H_nick}
\end{equation}
with parameters $J_{1}=22.6\,{\rm cm}^{-1}$, $J_{2}=-8.8\,{\rm cm}^{-1}$,
$J_{3}=-8.8\,{\rm cm}^{-1}$, and $g_{z}=2.2$, taken from Ref. \citep{Nakajima}.
The Hamiltonian is diagonalized exactly in the finite Hilbert space
of the four-spin cluster.

\subsubsection{Magnetic susceptibility}

The temperature dependence of the magnetic susceptibility $\chi(T)T$
is shown in Fig. \ref{nick_xt}. The exact results are in good agreement
with the experimental data reported in Ref. \citep{Nakajima}, confirming
that the set of exchange parameters $(J_{1},J_{2},J_{3})$ captures
the dominant magnetic interactions in complex \textbf{3}.

The coexistence of ferromagnetic $(J_{1}>0)$ and antiferromagnetic
$(J_{2},J_{3}<0)$ couplings leads to competing tendencies in the
spin alignment. As a result, the low-energy spectrum contains several
closely spaced states, which contribute to the thermal behavior of
the susceptibility.

In a tetranuclear nickel ions complex a quantum correlation between magnetic properties and logarithmic negativity, dependent on the external magnetic field, has been observed at low tempeartures.

\subsubsection{ Field dependence and level structure}

\begin{figure}[htt!]
\noindent\begin{minipage}[t]{1\columnwidth}%
(a)

\includegraphics[width=50mm]{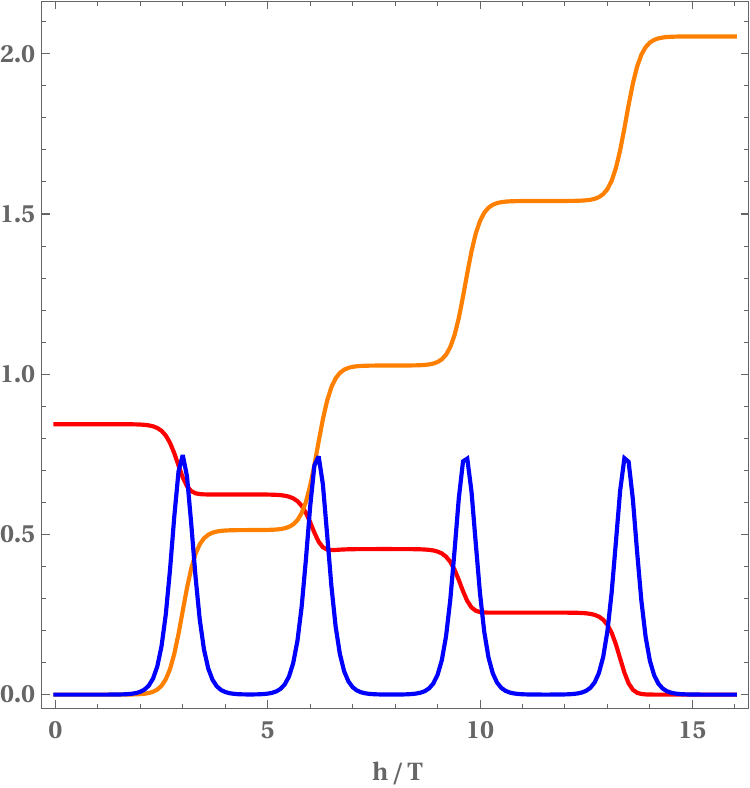}

(b)

\includegraphics[width=50mm]{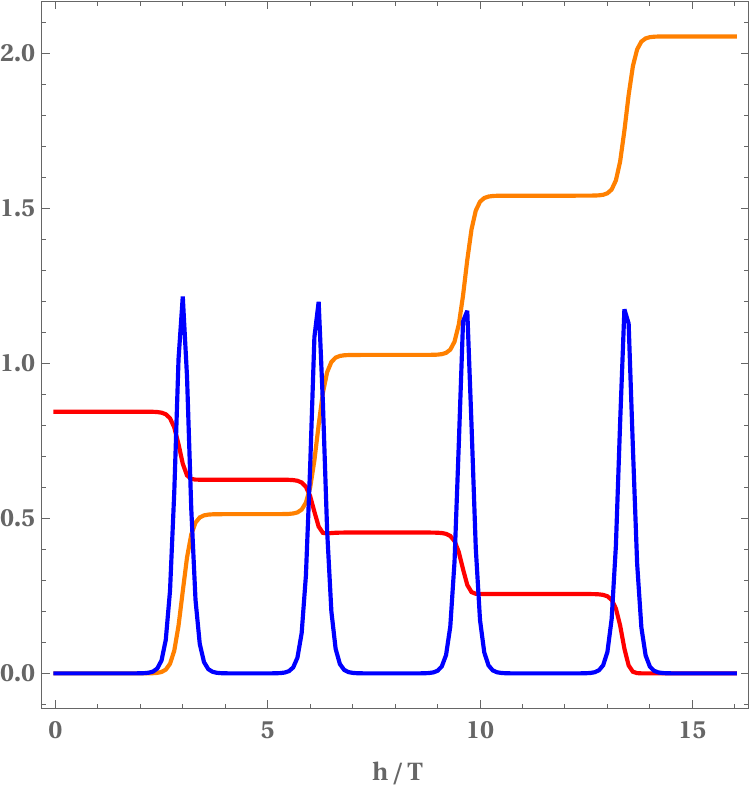}%
\end{minipage}

\caption{Logarithmic negativity $LN_{23}$ (red), magnetization $M$ (orange),
and magnetic susceptibility $\chi$ (blue) as functions of the magnetic
field h for the tetranuclear nickel complex \textbf{3}, with $J_{1}=22.6\,\mathrm{cm}^{-1}$,
$J_{2}=-8.8\,\mathrm{cm}^{-1}$, $J_{3}=-8.8\,\mathrm{cm}^{-1}$,
and $g_{z}=2.2$, at (a) $T=0.5\,\mathrm{K}$ and (b) $T=0.3\,\mathrm{K}$.}
\label{nick_ln23mx_03_05}
\end{figure}

The magnetic field dependence of the magnetization $M(h)$, magnetic susceptibility
$\chi(h)$, and logarithmic negativity $LN_{23}$ is shown in Fig. \ref{nick_ln23mx_03_05}.

As in the case of trinuclear complex, the dependence of logarithmic negativity $LN_{23}$ in the magnetic field for the tetranuclear nickel ions complex exhibits plateaus separated
by sharp jumps, whereas peaks are observed on the magnetic susceptibility curve.

The logarithmic negativity $LN_{23}$, magnetization M and magnetic susceptibility $\chi$ as functions of the magnetic field $h$ for the tetranuclear nickel complex 3 with parameters $J_1 = 22.6cm^{-1}, J_2=-8.8cm^{-1}, J_3 = -8.8cm^{-1}$ and $g=2.2$ are presented for various temperatures: (a) T = 0.5K and (b) T = 0.3K.

Within the finite-cluster description, these features originate from
field-induced rearrangements of the low-energy spectrum. The Zeeman
term favors states with larger total spin projection, and increasing
the magnetic field leads to successive changes in the ground state.
At low temperatures, $M(h)\approx-\frac{\partial E_{0}(h)}{\partial h}$,
so each change of the ground state produces a step in the magnetization,
while the susceptibility peaks signal the proximity of level crossings.

Due to the presence of competing exchange interactions, the sequence
of ground states is more intricate than in the trimer, reflecting
the interplay between different coupling paths in the cluster.

\subsubsection{Bond-resolved entanglement and competition of interactions}

\begin{figure}[htt!]
(a)

\includegraphics[width=50mm]{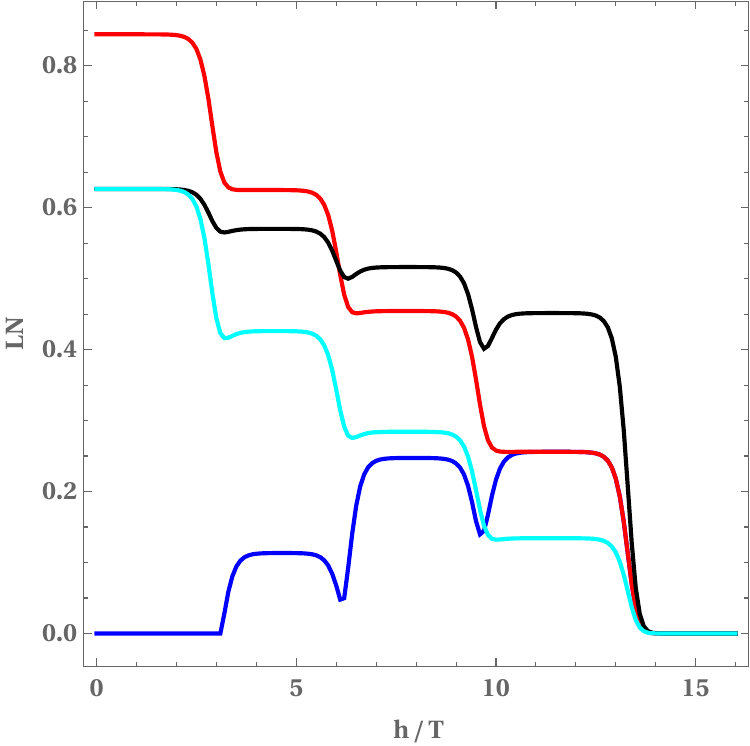}

(b)

\includegraphics[width=50mm]{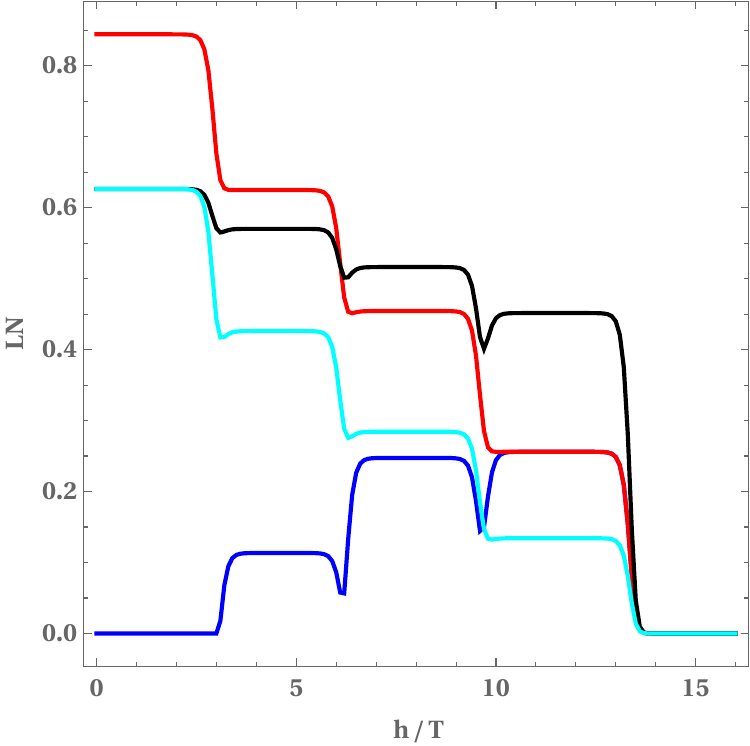} 

\caption{The logarithmic negativity $LN_{12}=LN_{34}$ (blue curve), $LN_{23}=LN_{14}$
(red curve), $LN_{24}$ (black curve), $LN_{13}$ (cyan curve) as
a function of the external magnetic field $h$ for tetranuclear nickel
complex \textbf{3} ($J_{1}=22.6\mathrm{cm}^{-1}$, $J_{2}=-8.8\mathrm{cm}^{-1}$,
$J_{3}=-8.8\mathrm{cm}^{-1}$, $g_{z}=2.2$), at (a) $T=0.5K$ and
(b) $T=0.3K$.}
\label{nick_ln_03_05}
\end{figure}

A central feature of the tetranuclear cluster is the possibility of
analyzing bond-resolved entanglement. The logarithmic negativities
$LN_{ij}$ for different pairs of spins are shown in Fig. \ref{nick_ln_03_05}.

Several important observations can be made:

First, the relations
\[
LN_{12}=LN_{34},\qquad LN_{23}=LN_{14},
\]
follow from the symmetry of the exchange network shown in Fig. \ref{scheme},
which implies equivalence between these pairs of sites. This symmetry
is directly reflected in the entanglement structure.

Second, the different bonds exhibit distinct behaviors as a function
of the magnetic field. In particular, some pairs show strong entanglement
in certain field regions while others are weakly entangled. This behavior
reflects the competition between ferromagnetic and antiferromagnetic
interactions in the Hamiltonian. The ferromagnetic coupling $J_{1}$
tends to align spins and suppress entanglement, whereas the antiferromagnetic
couplings $J_{2}$ and $J_{3}$ favor the formation of quantum-correlated states.

As the magnetic field increases, the ground state evolves, and the
balance between these competing interactions changes. This leads to
a redistribution of quantum correlations between different bonds,
which is directly captured by the behavior of $LN_{ij}(h)$.

Third, the boundaries of the entanglement plateaus for different pairs occur at the same critical fields. This indicates that the changes in entanglement are not local but are associated with global rearrangements
of the ground-state wave function of the cluster. In other words, the same level crossings that generate magnetization plateaus and susceptibility peaks also determine the structure of pairwise entanglement throughout the system.

\subsubsection{Correlation between magnetic and entanglement properties}

The combined behavior of magnetization, susceptibility, and logarithmic negativity, shown in Fig. \ref{nick_ln23mx_03_05}, demonstrates a
clear correspondence between these quantities. The magnetization steps,
susceptibility peaks and changes in entanglement all occur at the
same field values.

This correspondence reflects a common underlying mechanism: the field-driven
evolution of the low-energy eigenstates of the Hamiltonian (\ref{H_nick}).
Each ground-state transition modifies both the macroscopic magnetic
response and the microscopic distribution of quantum correlations.

\subsubsection{Summary of the tetranuclear nickel complex}

In summary, the tetranuclear nickel complex \textbf{3} exhibits a
rich interplay between competing exchange interactions, magnetic response,
and quantum correlations. The exact finite-cluster analysis shows
that the magnetization plateaus, susceptibility peaks and bond-resolved
entanglement are all governed by the structure of the low-energy spectrum.

In contrast to the trinuclear case, the presence of multiple competing
couplings leads to a nontrivial spatial redistribution of entanglement
between different pairs of spins. 

\subsection{ Tetranuclear Cobalt complex $[\text{Co}_{4}(\text{H}{\bf \text{\textbf{L}}^{1}})_{2}(\text{OAc})_{6}(\text{MeOH})_{2}]$
4 (complex 4a \citep{Nakajima})}\label{sec:4b}

The tetranuclear cobalt complex $[{\rm Co}_{4}({\rm HL}_{1})_{2}({\rm OAc})_{6}({\rm MeOH})_{2}]$
reported in Ref. \citep{Nakajima} is structurally analogous to the
nickel complex \textbf{3} discussed above, with $Co^{2+}$ ions replacing
Ni(II). Each cobalt ion carries an effective spin S=3/2, and the presence
of strong spin-orbit coupling leads to pronounced magnetic anisotropy.
As a result, this system exhibits a more complex \textbf{4} magnetic
and entanglement structure than its nickel counterpart.

The exchange topology is the same as in Fig. (\ref{scheme}), and
the system is described by the Hamiltonian

\begin{equation}
\begin{aligned}\mathcal{H}=-J_{1}(\mathbf{S}_{1}\cdot\mathbf{S}_{2}+\mathbf{S}_{3}\cdot\mathbf{S}_{4})-J_{2}(\mathbf{S}_{2}\cdot\mathbf{S}_{3}+\mathbf{S}_{4}\cdot\mathbf{S}_{1})\\
-J_{3}\mathbf{S}_{1}\cdot\mathbf{S}_{3}-g_{x}\mu_{B}\sum^{4}_{i=1}S^{x}_{i}h_{x}-g_{z}\mu_{B}\sum^{4}_{i=1}S^{z}_{i}h_{z},
\end{aligned}
\label{H_co}
\end{equation}
with parameters $J_{1}=1.69\,{\rm cm}^{-1}$, $J_{2}=-1.16\,{\rm cm}^{-1}$,
$J_{3}=-1.77\,{\rm cm}^{-1}$, $g_{x}=4.9$, and $g_{z}=2.1$, taken
from Ref. \citep{Nakajima}. The inclusion of both longitudinal and
transverse field components reflects the anisotropic magnetic response
of $Co^{2+}$ ions.

\begin{figure}
\raggedright
\includegraphics[scale=0.42]{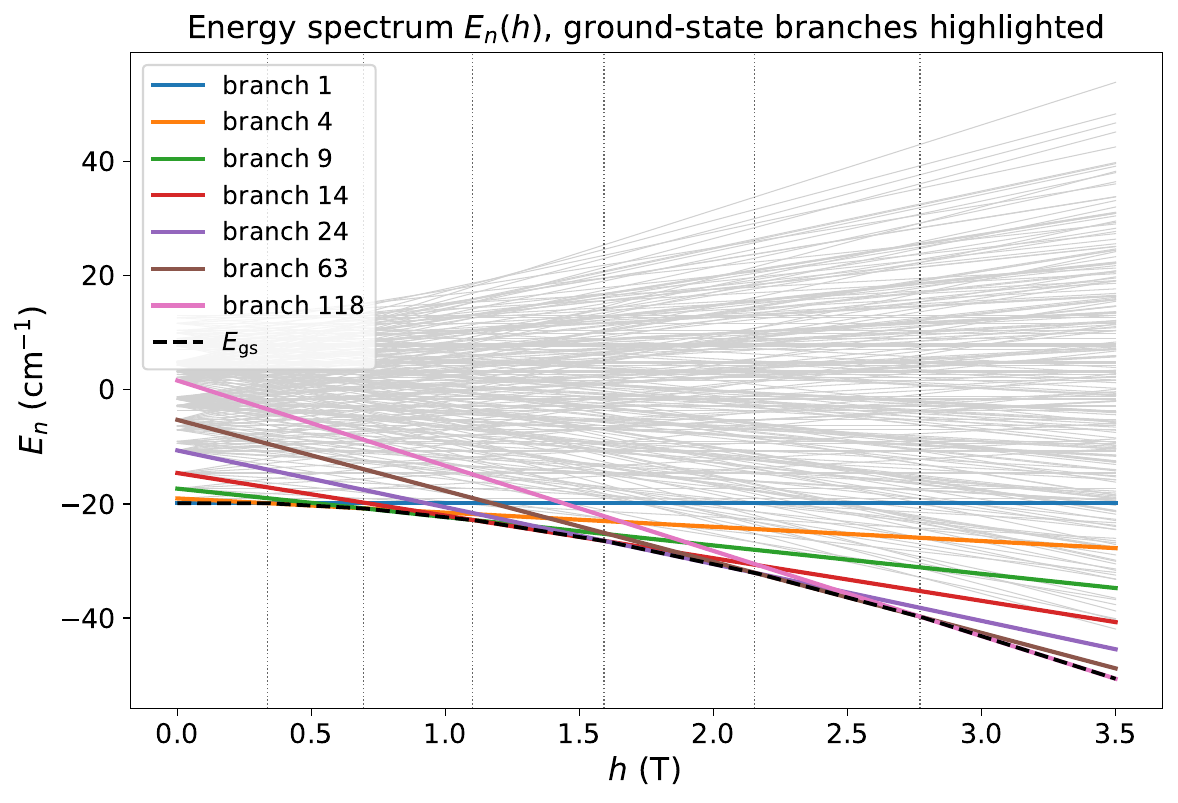}\caption{Energy spectrum $E_{n}(h)$ as a function of the magnetic field $h$
for the tetranuclear cobalt complex \textbf{4} ($h_{x}=h_{z}=h$),
with $J_{1}=1.69\,\mathrm{cm}^{-1}$, $J_{2}=-1.16\,\mathrm{cm}^{-1}$,
$J_{3}=-1.77\,\mathrm{cm}^{-1}$, $g_{x}=4.9$, and $g_{z}=2.1$.
All 256 levels are shown in gray, while ground-state branches are
highlighted. The dashed line indicates the ground-state energy, and
vertical dotted lines mark the critical fields.}

\label{Fig-spc-4}
\end{figure}

To make the spectral origin of the field-dependent response explicit,
we analyze the full energy spectrum of the tetranuclear cobalt complex
\textbf{4} as a function of the applied magnetic field, shown in Fig.\ref{Fig-spc-4}.
Due to the larger local spin $S=3/2$ and the presence of multiple
exchange pathways, the Hilbert space is substantially enlarged ($4^{4}=256$),
resulting in a dense spectrum of low-energy states. Nevertheless,
only a small subset of eigenstates becomes the ground state in successive
field intervals. These branches are highlighted in the figure, while
the remaining levels are shown in gray.

This demonstrates that the macroscopic response is controlled by a
reduced set of competing eigenstates, despite the large Hilbert space.
The sequence of ground-state crossings visible in Fig.\ref{Fig-spc-4}
determines the magnetization steps and the corresponding features
in the susceptibility and logarithmic negativity discussed above.
Compared to the nickel tetramer, the cobalt system exhibits a more
intricate pattern of crossings, reflecting the larger spin and the
competition between different interaction channels.

\subsubsection{Magnetic susceptibility}

\begin{figure}[htt!]
\includegraphics[width=60mm]{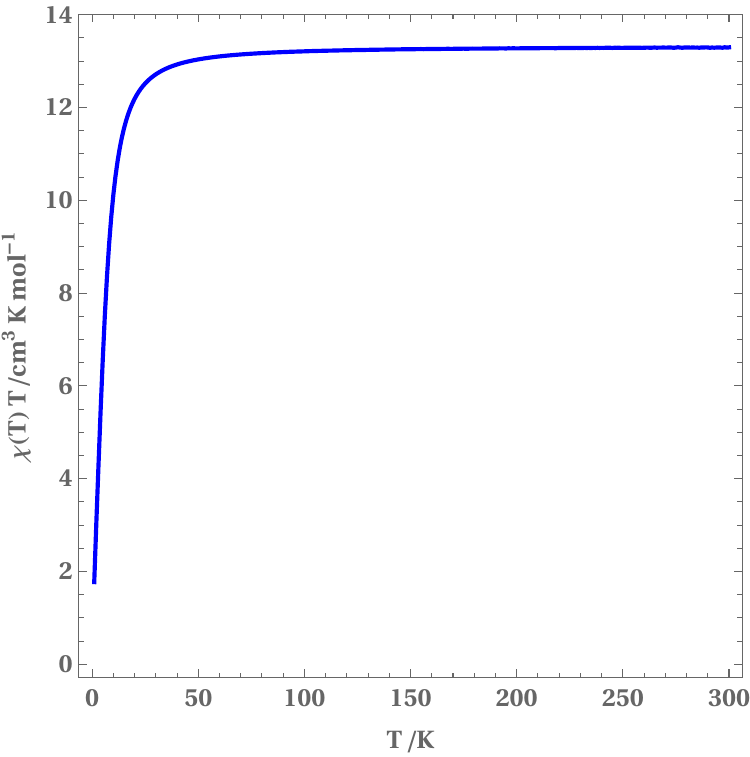} \caption{Temperature dependence of $\chi T$ for the tetranuclear cobalt complex
\textbf{4}, with $J_{1}=1.69\,\mathrm{cm}^{-1}$, $J_{2}=-1.16\,\mathrm{cm}^{-1}$,
$J_{3}=-1.77\,\mathrm{cm}^{-1}$, $g_{x}=4.9$, and $g_{z}=2.1$.}
\label{co_xt}
\end{figure}

The temperature dependence of the magnetic susceptibility $\chi(T)T$
is shown in Fig. (\ref{co_xt}). The exact results reproduce the experimental
behavior reported in Ref. \citep{Nakajima}, confirming that the effective
Hamiltonian (\ref{H_co}) captures the essential features of the exchange
interactions and anisotropy in the cobalt complex.

Compared to the nickel case, the smaller magnitude of the exchange
couplings and the larger local spin lead to a denser set of low-energy
states, which contributes to the enhanced thermal response of the
susceptibility.

\subsubsection{Magnetic field dependence}

\begin{figure}[htt!]
(a)

\includegraphics[width=50mm]{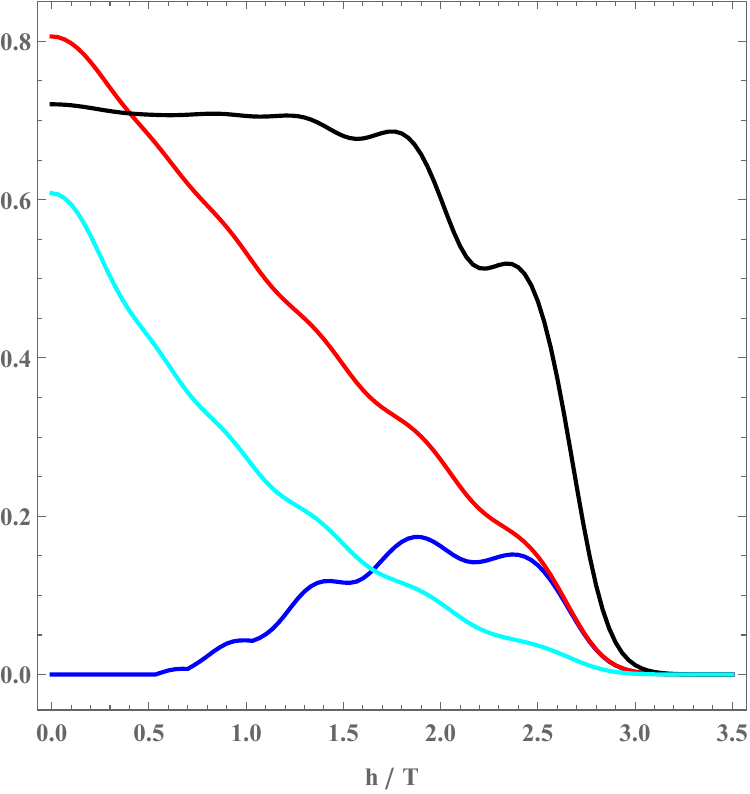}

(b)

\includegraphics[width=50mm]{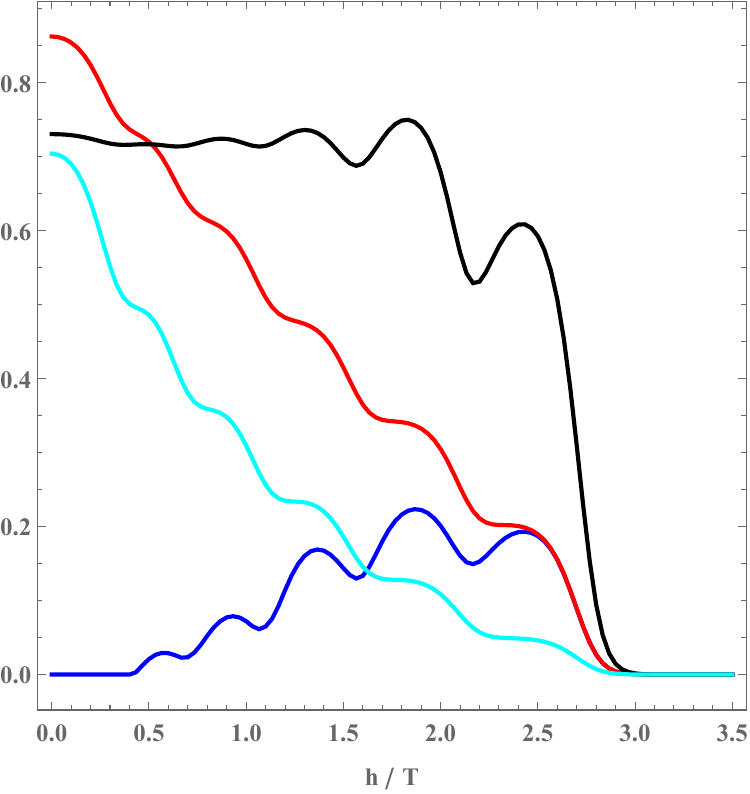}

(c)

\includegraphics[width=50mm]{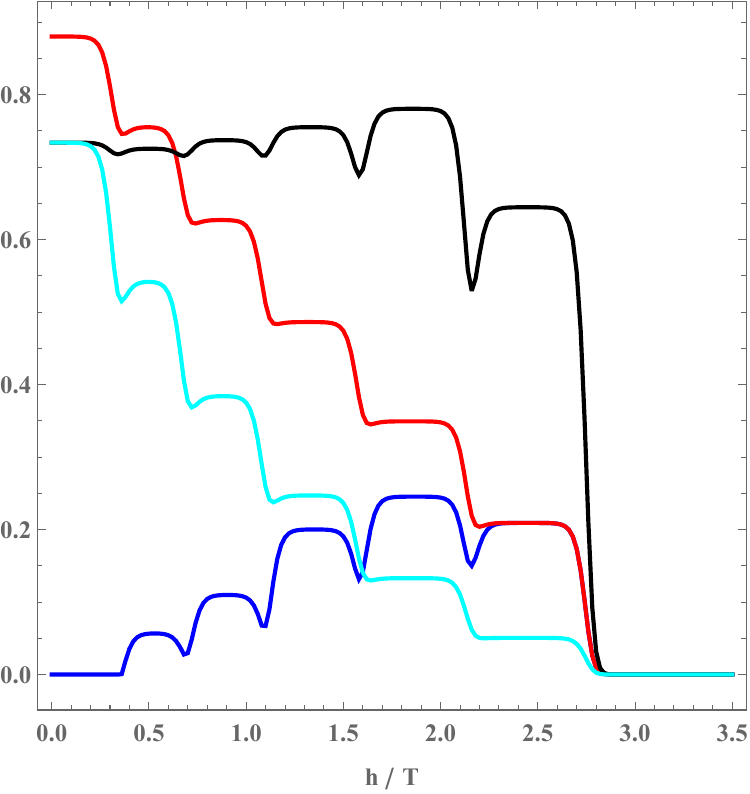}

\caption{The logarithmic negativity $LN_{12}=LN_{34}$ (blue curve), $LN_{23}=LN_{14}$
(red curve), $LN_{24}$ (black curve), $LN_{13}$ (cyan curve) as
a function of the external magnetic field $h$ for tetranuclear cobalt
complex \textbf{4} ($J_{1}=1.69\mathrm{cm}^{-1}$, $J_{2}=-1.16\mathrm{cm}^{-1}$,
$J_{3}=-1.77\mathrm{cm}^{-1}$, $g_{x}=4.9$, $g_{z}=2.1$) at (a)
$T=0.5\mathrm{K}$, (b) $T=0.3K$ and (c) $T=0.1\mathrm{K}$.}
\label{co_ln_03_05}
\end{figure}

The field dependence of the logarithmic negativities $LN_{ij}(h)$
for different spin pairs is shown in Fig. \ref{co_ln_03_05}. 
The logarithmic negativity $LN_{12} = LN_{34}$ (blue curve), $LN_{23}=LN_{14}$ (red curve), $LN_{24}$ (black curve) $LN_{13}$ (cyan curve) as a function of the external magnetic field $h$ for tetranuclear cobalt complex 4 with parameters $J_1 = 1.69cm^{-1}, J_2=-1.16cm^{-1}, J_3 = -1.77cm^{-1}, g_z = 2.1, g_x=4.9$, which are presented for various temperatures: (a) $T =0.5$K, (b) $T=0.3$K and $T=0.1$K.

As in
the nickel tetramer, the entanglement exhibits plateau-like structures
with boundaries that coincide for different pairs of sites, indicating
that the underlying mechanism is again the evolution of the low-energy
spectrum under the applied field.

However, an important difference arises from the presence of anisotropy.
The transverse field term proportional to $h_{x}$ does not commute
with the longitudinal spin component $S^{z}_{{\rm tot}}$, leading
to mixing between states with different spin projections. As a result,
the level crossings that are sharp in the purely longitudinal-field
case are generally transformed into avoided crossings when a transverse
component is present.

This mixing modifies the structure of the eigenstates and leads to
smoother variations of the entanglement as a function of the magnetic
field. At the same time, the anisotropic g-factors $(g_{x}\neq g_{z})$
imply that the response of the system depends sensitively on the direction
of the applied field.

\subsubsection{Correlation with magnetic observables}

The  behavior of 
logarithmic negativity is shown in Fig. \ref{co_ln_03_05} for different temperatures. As in the previous cases, the main features of these quantities occur at the same field values, indicating a strong correlation between magnetic and entanglement properties.

\subsubsection{Summary of the tetranuclear cobalt complex}

In summary, the tetranuclear cobalt complex \textbf{4} combines competing exchange interactions, resulting in a rich interplay between magnetic and quantum correlation properties. The exact finite-cluster analysis shows that the magnetization, susceptibility and bond-resolved entanglement are determined by the structure of the low-energy spectrum as in the nickel case.

\section{Conclusion}\label{sec:5}

In this work, we have investigated the magnetic properties and quantum
entanglement of trinuclear and tetranuclear complexes containing $Ni^{2+}$
and $Co^{2+}$ ions, using an exact finite-cluster approach based on experimentally
motivated Hamiltonians. By diagonalizing the corresponding spin models,
we obtained the temperature dependence of the magnetic susceptibility
as well as the field dependence of the magnetization, magnetic susceptibility,
and logarithmic negativity.

The calculated susceptibility curves are in good agreement with the
experimental data reported in Refs. \citep{Naiya,Berry,Nakajima},
confirming that the effective cluster Hamiltonians provide an accurate
description of the dominant magnetic interactions in these compounds.
Beyond this agreement, our analysis reveals a clear correspondence
between magnetic observables and quantum correlations at low temperatures.

A central result of this work is that the magnetization plateaus,
peaks in the magnetic susceptibility, and variations of the logarithmic
negativity all originate from the same underlying mechanism, namely
the field-driven evolution of the low-energy spectrum of the finite
spin clusters. In particular, changes in the ground state induced
by the external magnetic field lead simultaneously to discontinuities
in the magnetization, enhanced magnetic response, and a redistribution
of pairwise entanglement.

For the trinuclear complexes, this correspondence reflects the sequence
of level crossings associated with the discrete spectrum of the spin-1
and spin-3/2 trimers. Furthermore, the antiferromagnetic trinuclear complex of $Co^{2+}$ ions exhibit frustration. In the tetranuclear complexes, the situation
is enriched by the presence of competing exchange interactions, which
give rise to a nontrivial spatial structure of quantum correlations.
The bond-resolved logarithmic negativities demonstrate that the entanglement
is redistributed among different pairs of spins as the magnetic field
is varied, providing direct insight into the competition between ferromagnetic
and antiferromagnetic couplings.

In the cobalt-based systems, the inclusion of anisotropic interactions
and transverse magnetic field components further modifies the spectral
structure by inducing mixing between spin states. This leads to smoother
variations of the magnetic and entanglement properties and highlights
the role of anisotropy as a control parameter for quantum correlations
in molecular spin clusters.

Overall, our results show that logarithmic negativity serves as a
sensitive probe of the microscopic rearrangement of spin correlations
associated with field-induced ground-state transitions. The combined
analysis of magnetic observables and entanglement thus provides a
unified picture of the interplay between spectrum, magnetism, and
quantum correlations in finite spin systems.

These findings are relevant for the study of molecular magnets and
low-dimensional quantum spin systems, and may be useful for future
investigations of quantum information processing and spin-based technologies,
where controlled manipulation of entanglement and magnetic properties
is of central importance \citep{Han2023,MacDonald,Calvo}.

Comparing the three systems, we observe that increasing the local
spin and the number of interacting sites leads to a denser low-energy
spectrum and a larger number of competing ground-state branches. The
presence of the DM interaction further lifts degeneracies and shifts
the crossing fields. Nevertheless, in all cases, the magnetic and
entanglement properties are governed by the same underlying mechanism
of field-induced level crossings.

Our results indicate a correlation between magnetization jumps, magnetic susceptibility peaks, and logarithmic negativity—considered as functions of the external magnetic field—for trinuclear and tetranuclear $Ni^{2+}$ and $Co^{2+}$ ion complexes at low temperatures.
Future experimental studies of trinuclear and tetranuclear complexes of $Ni^{2+}$ and $Co^{2+}$  ions in external magnetic fields at low temperatures are of interest.

\section{Acknowledgments}

O. R. acknowledges partial financial support from the Brazilian agencies
CNPq, CAPES, and FAPEMIG. We acknowledge the receipt of a grant in
frame of the research project 21AG-1C006: “Quantum Magnetic Properties,
Correlations, Thermal Entanglement of Metal Containing Compounds”. 

\nocite{*}
\bibliographystyle{apsrev4-2}
\bibliography{apsref}
\end{document}